# Two-Dimensional Altermagnetism and Intertwined Orders in the Layered $V_2Se_2O$ Family

Xingkai Cheng[1] and Junwei Liu[1,2,*]

1. Department of Physics, The Hong Kong University of Science and Technology, Hong Kong SAR, China

2. IAS Center for Quantum Matter, The Hong Kong University of Science and Technology, Hong Kong SAR, China

[*]E-mail: liuj@ust.hk

Identified as the momentum-space characteristic of altermagnets, crystal-symmetry-paired spin–momentum locking (CSML) provides a unified framework to understand novel responses in these unconventional spin-splitting antiferromagnets by revealing the corresponding microscopic mechanisms [1,2]. Simultaneously, the CSML-governed features serve as the experimental fingerprint identifying altermagnetism [3,4]. Recently, a series of scanning tunneling microscopy (STM) studies of the intercalated $V_2Se_2O$ family has unified these concepts within a single microscopic framework by simultaneously resolving CSML signatures in both real and momentum space [5–10]. Here we discuss how these developments provide a systematic approach to identifying altermagnetism through complementary dual-space measurements, combining real-space imaging of the $C$-paired sublattices with momentum-space scattering signatures governed by CSML. Together, these observations establish two-dimensional altermagnetism in the $V_2Se_2O$ family. We further explore how the interplay of CSML with interlayer magnetic order, quasi-one-dimensional electronic structures and density-wave orders gives rise to novel phenomena in the $V_2Se_2O$ family.

## 1. From *C*-paired spin–momentum locking to the $V_2Se_2O$-family altermagnets

*C*-paired spin–valley locking (CSVL) was first proposed in 2021 by Liu and coworkers as a generic and characteristic feature of spin-splitting antiferromagnets (whose collinear class is now widely known as altermagnets) and was predicted to exist in the $V_2Se_2O$-family materials in the same work [1]. The broader CSML framework not only classifies spin-texture distributions in momentum space but also identifies distinct microscopic origins of novel responses in spin-splitting antiferromagnets [2], thereby providing a unified theoretical foundation for understanding and utilizing altermagnets and other spin-splitting antiferromagnets. For example, when the crystal symmetry $C$ (rotation or mirror) connects opposite sublattices in real space (Fig. 1a, b), it simultaneously ensures opposite spin polarizations at symmetry-related momenta $E(k,\uparrow) = E(Ck,\downarrow)$ (Fig. 1c), thereby providing a crystal-symmetry-based classification of spin textures for altermagnets. Meanwhile, by revealing the symmetry-paired relations between momentum-space states via coset decomposition, CSML identifies two distinct microscopic mechanisms for unconventional responses: occupation imbalance when coset-representative symmetry is broken, and spin-tilting when the little co-group is broken. Consequently, CSML provides an intuitive physical foundation for understanding altermagnetism, designing routes to novel responses, and identifying altermagnetic order experimentally.

Another significant aspect lies in the layered $V_2Se_2O$-family altermagnets, which offer a versatile material platform for designing altermagnetic candidates through intercalation and isovalent substitution [11]. In 2025, spin-resolved angle-resolved photoemission spectroscopy (ARPES) verified CSML in Rb-intercalated $V_2Te_2O$ and K-intercalated $V_2Se_2O$ by revealing opposite spin polarizations between *C*-paired momenta, establishing momentum-space evidence of altermagnetic order [3,4]. However, these momentum-space measurements are complicated by realistic limitations, including magnetic domains, interlayer stacking orders, lattice distortions, nonstoichiometry and strain, which all obscure the observed signatures and make it challenging to extract the intrinsic signal contributed by altermagnetism.

Therefore, unambiguously capturing altermagnetic order requires the simultaneous probing of *C*-paired features in dual space, calling for a toolkit capable of revealing both real- and momentum-space orders. In this context, atomically resolved STM with a spin-sensitive tip provides a uniquely suited platform.

## 2. Connecting real- and momentum-space spin signatures with spin-polarized STM

Identifying altermagnetic order requires establishing how the crystal symmetry $C$ connects opposite-spin sublattices in real space and relates opposite spin-polarized states in momentum space. Therefore, STM serves as an effective measurement tool, as atomically registered spectroscopy identifies the local environment, while quasiparticle interference (QPI) probes electronic states in momentum space. Conventional spin-averaged STM already provides evidence for the consequences of this correspondence. For example, in Rb-intercalated $V_2Te_2O$, QPI measurements reflect the opposite spin polarizations of the *C*-paired valleys, in agreement with spin-resolved ARPES and theoretical calculations [3]. Specifically, retained intravalley QPI scattering, together with suppressed intervalley scattering, provides compelling evidence for altermagnetic order by revealing the direct consequence of CSML. However, these spin-averaged STM studies provide insightful hints or direct consequences of CSML and altermagnetic order, rather than resolving them directly, motivating experiments in which the spin sensitivity of the tunneling junction can be controlled, a challenge that has been addressed by recent studies using magnetic or topological-material-based spin-polarized tips [6–9].

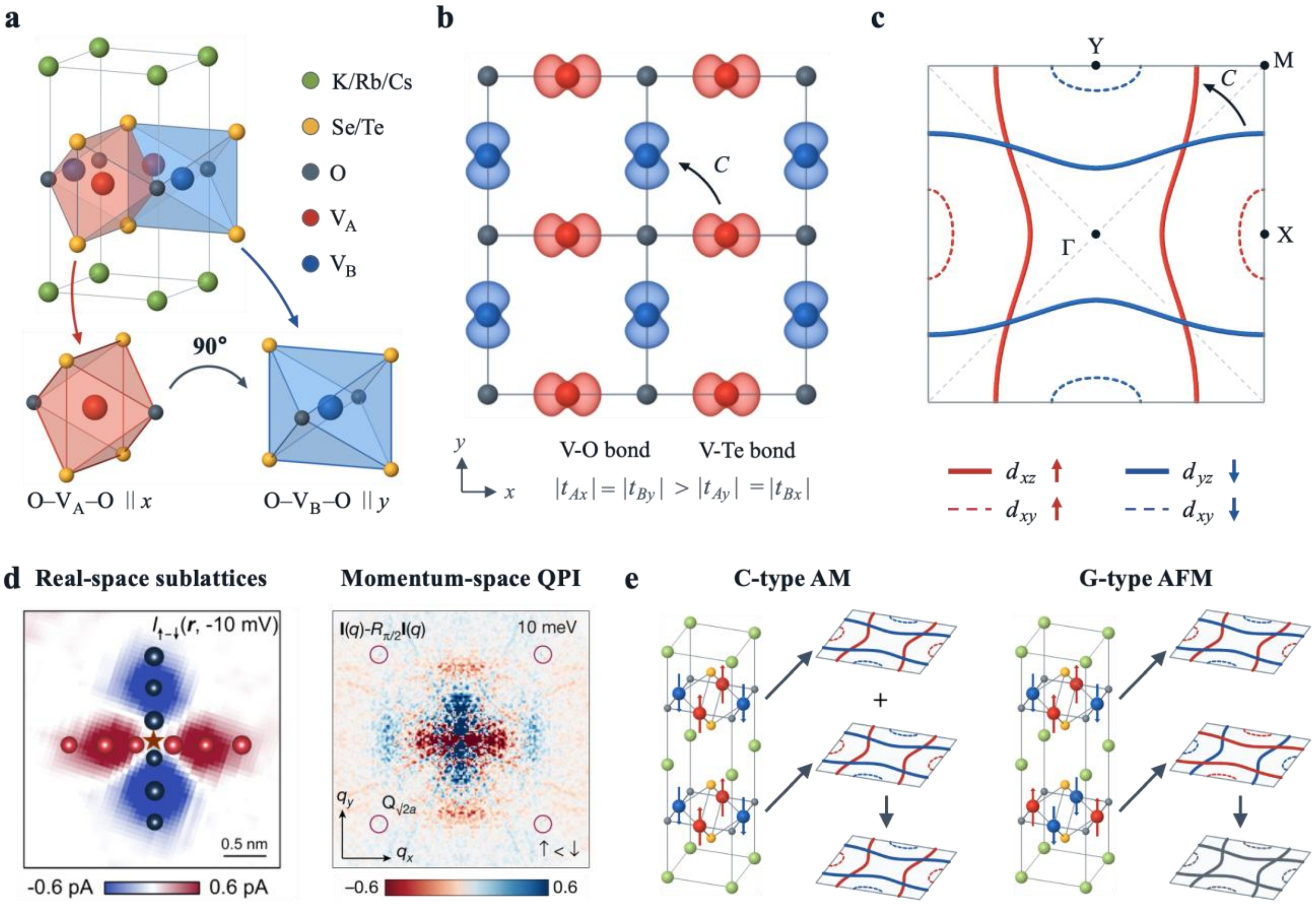

**Fig. 1 *C*-paired signatures of the $V_2Se_2O$ family in real and momentum space.** a, Crystal structure of $V_2Se_2O$-family altermagnets and enlarged views of the two $VO_2Se_4$ octahedra centred on $V_A$ and $V_B$, related by a 90° rotation about the c axis. b, Top view of the $V_2O$ plane, illustrating the orbital-dependent hopping anisotropy on the two V sublattices. c, Fermi surface (FS) without spin–orbit coupling, where the quasi-one-dimensional bands are contributed by $d_{xz}$ and $d_{yz}$. d, Complementary spin-sensitive STM signatures in real and momentum space. Left, spin-dependent tunnelling-current contrast measured with a Cr tip in $RbV_2Se_2O$, revealing opposite spin polarizations on the two V sublattices [8]. Right, anisotropic quasiparticle interference (QPI) contrast at +10 meV measured with an $α$-$Bi_4Br_4$ tip in $KV_2Se_2O$ [6]. e, C-type and G-type interlayer magnetic configurations and their corresponding layer-resolved and global FSs.

Before turning to spin-polarized STM, it is worth noting that intrinsic spin defects can themselves act as an effective spin-selective probe. In Cs-intercalated $V_2Se_2O$, Fu et al. use a conventional PtIr tip to image both a unidirectional static charge modulation (with period $2a_0$) around defects on diagonal spin-defect lines and elliptical charging rings between the lines, revealing the anisotropic electronic properties and local $C_2$ sublattice symmetry [5]. Critically, the charge modulation keeps a constant orientation along each line and rotates by 90° on adjacent lines, whereas the elliptical charging rings display either of two orthogonal long axes, possibly reflecting competing influences from the two neighboring spin-defect lines. Together with spin density calculations of defect states, these orthogonal $C_2$ patterns indicate the anisotropic local environments and opposite spin polarizations of the *C*-paired V sublattices. Meanwhile, the agreement between QPI measurements and spin-conserving scattering calculations provides complementary evidence for CSML, offering an intrinsic probe route with a spin-averaged tip.

The topological-tip approach employs helical boundary states in which an electron's spin is locked to its direction of motion. Consequently, reversing the sample-bias polarity reverses the tunneling current direction and switches the majority-spin channels. In K-intercalated $V_2Se_2O$, the $α$-$Bi_4Br_4$ helical-edge probes used by Wang et al. [6] and the $SmB_6$-nanowire surface-state probes used by Yang et al. [7] provide compelling momentum- and real-space evidence for *d*-wave altermagnetic order. In momentum space, spin-polarized QPI patterns reveal pronounced anisotropy between orthogonal scattering directions associated with the *C*-paired X and Y valleys under a given bias and the resulting majority-spin selection (Fig. 1d, right). Importantly, this anisotropy reverses sign when the sample-bias polarity is reversed. Combined with conventional-tip and spin-degenerate antiferromagnet benchmarks, together with consistent spin-selective QPI calculations, these momentum-space observations suggest opposite spin polarizations at symmetry-paired momenta, providing direct evidence of CSML and altermagnetism. In real space, atomic registry measurements provide spectroscopic evidence by revealing distinct spin responses among *C*-paired sublattices. For example, the $\alpha$-$Bi_4Br_4$ study identifies checkerboard antiferromagnetic order at symmetry-connected V sites via bias-difference reconstructions, and opposite field-induced energy shifts of orthogonally extended defect excitations further support opposite spin polarizations. Moreover, vector-field spectroscopy establishes their predominantly out-of-plane magnetic response, implying the orientation of the magnetic order [6]. Complementarily, the $SmB_6$ study reveals a near-$\pi$ phase difference between orthogonal Friedel standing waves at 4.9 K, which is strongly suppressed upon warming to 11.4 K, potentially reflecting reduced spin sensitivity of the tip. Together with QPI calculations examining different defect types, these observations support opposite spin polarizations of orthogonal standing waves and associated *C*-paired V sublattices [7].

The second approach utilizes spin-polarized states of magnetic tips. Reversing the tip magnetization switches the majority-spin selection at a fixed sample bias without changing the probed electronic energy. For example, Fu et al. use Cr tips to resolve spin-polarized elliptical charging rings [5], Wang et al. use Fe-coated PtIr tips to resolve magnetic order in $Fe_{1+x}Te$ and FeGe, benchmarking the spin sensitivity of the $\alpha$-$Bi_4Br_4$ probes [6]. Meanwhile, Mu et al. [8] and Gu et al. [9] use Cr tips to investigate Rb- and K-intercalated $V_2Se_2O$, respectively, obtaining dual-space signatures like the topological-tip studies. In momentum space, reversing the tip polarization at fixed bias reverses the anisotropy between orthogonal scattering directions in spin-sensitive QPI [8,9]. Together with QPI calculations for different defect types [8], this observation demonstrates opposite spin polarizations at *C*-paired momenta, thereby verifying CSML. In real space, Mu et al. resolve opposite spin polarizations in orthogonal defect-induced standing waves, while atomic-resolution imaging identifies opposite spin polarizations on *C*-paired V sublattices (Fig. 1d, left). They further report that these standing waves are modulated by an incommensurate stripe spin-density wave, with the dominant spin channel and standing-wave orientation switching between neighbouring stripe regions. Together, these observations establish a unified picture of quadruple spin-texture locking [8]. Importantly, measurements performed at zero field reproduce similar spin-resolved features in both spaces, suggesting an intrinsic altermagnetic origin and establishing that the external field serves as a switching tool but is not necessary during measurement. Additionally, Gu et al. extend this approach to interlayer magnetism in K-intercalated $V_2Se_2O$ by comparing the spin-sensitive QPI contrast across single-unit-cell steps. This contrast is either preserved or reversed between adjacent terraces, revealing the coexistence of C-type and G-type interlayer magnetic order [9].

Taken together, these topological- and magnetic-tip-based spin-polarized STM studies provide converging evidence for altermagnetic order in the $V_2Se_2O$ family. This dual-space framework establishes *C*-paired signatures in both spaces as mutually complementary evidence for altermagnetism: atomically registered spin signatures identify the AFM order of *C*-paired sublattices in real space, while spin-resolved QPI patterns verify CSML in momentum space. Within this framework, diverse defect-induced excitations, magnetic-field responses and stripe-order modulated scattering further reinforce the verification of *C*-governed altermagnetism, while layer degrees of freedom, Fermi-surface features and collective density-wave orders also enrich the physics and will be discussed in detail in the next section. Table 1 summarizes the complementary roles of the available STM studies across the $V_2Se_2O$ family.

**Table 1. Complementary real- and momentum-space evidence in $V_2Se_2O$-family altermagnets.**

| Material | Real-space evidence | Momentum-space evidence |
| --- | --- | --- |
| Rb-intercalated $V_2Te_2O$ (W tip) [3] | STM characterizes the surface structure, indicating the sublattice environments on $C$-paired sublattices. | Suppressed opposite-spin intervalley QPI and retained same-spin intravalley QPI patterns jointly verify CSML. |
| K-intercalated $V_2Se_2O$ (Spin-ARPES) [4] | NMR suggests compatible altermagnetic order on $C$-paired sublattices. | No QPI reported; opposite spin polarizations at $C$-paired momenta are established by spin-resolved ARPES. |
| Cs-intercalated $V_2Se_2O$ (PtIr tip & Cr tip) [5] | Unidirectional charge modulations and orthogonal elliptical charging rings are induced by spin-polarized defects, with their spin polarization verified by magnetic-tip imaging and spin-density calculations. | Absence of spin-flip scattering in QPI, consistent with spin-conserving scattering in calculations. |
| K-intercalated $V_2Se_2O$ ($\alpha$-$Bi_4Br_4$ tip & benchmark Fe-coated PtIr tip) [6] | Checkerboard AFM order is identified at $C$-paired sublattices. Vector-field tunnelling spectroscopy reveals opposite energy shifts of excitations along orthogonal crystal axes, with a predominantly out-of-plane magnetic response. | Spin-sensitive QPI anisotropy between $C$-paired scattering channels reverses sign with sample-bias polarity; combined with tip benchmarks and calculations, it supports opposite spin polarizations and thus verifies CSML. |
| K-intercalated $V_2Se_2O$ ($SmB_6$ tip) [7] | Orthogonal Friedel standing waves around individual defects exhibit a near-$\pi$ phase difference, indicating opposite spin polarizations both in these waves and on the associated $C$-paired sublattices. | Spin-sensitive QPI intensity anisotropy between orthogonal channels reverses sign with sample-bias polarity, verifies the CSML together with calculations. |
| Rb-intercalated $V_2Se_2O$ (Cr tip) [8] | Atomic-resolution imaging identifies opposite spin polarizations on $C$-paired sublattices and in orthogonal standing waves, consistent with systematic simulations across different defect types. The stripe SDW selectively enhances alternating spin channels. | Anisotropy between orthogonal QPI scattering channels reverses with tip magnetization, verifying CSML in agreement with calculations. Zero-field measurements reproduce these dual-space spin-resolved features. |
| K-intercalated $V_2Se_2O$ (Cr tip) [9] | Orthogonal standing waves show opposite spin contrast. This contrast is either preserved or reversed between adjacent terraces, revealing coexisting C-type and G-type interlayer magnetic order. | The anisotropic spin-contrast QPI pattern verifies CSML, while its sign is either preserved or reversed across layers, confirming coexisting C- and G-type magnetic configurations. |
| Rb-intercalated $V_2Te_2O$ (W tip) [10] | A series of charge-order modulations exhibits systematic doping- and temperature-dependent evolution. | QPI patterns reveal a hierarchy of coupled density-wave instabilities, explained by Landau theory. |

## 3. Interlayer magnetism and emergent electronic order

### *Layered properties*

The $V_2Se_2O$ family represents the only verified class of van der Waals altermagnets to date. The negligible $k_z$ dispersion observed experimentally further confirms its quasi-two-dimensional character. This weak interlayer coupling not only establishes the intercalated $V_2Se_2O$ family as a versatile platform for material design via isovalent substitution, but also provides a promising route to exfoliation, layer-number tunability and heterostructure integration with superconductors or topological materials. Moreover, it introduces the layer degree of freedom as an additional tuning parameter. For example, in such layered crystals, interlayer magnetic order governs how the layer-resolved CSML textures combine in the bulk: C-type stacking aligns them identically across layers to preserve bulk altermagnetism, whereas G-type stacking alternates their sign between adjacent layers and restores bulk spin degeneracy (Fig. 1e).

Critically, this uncertainty in interlayer order should be distinguished from the established CSML physics and associated $d$-wave altermagnetism within an individual layer. In realistic systems, the extremely weak interlayer coupling allows the coexistence of both C-type and G-type magnetic orders in this family. Specifically, across a one-unit-cell step in K-intercalated $V_2Se_2O$, the sign of the spin-contrast QPI pattern is either preserved or reversed in different regions, suggesting the coexistence of C-type and G-type configurations [9]. This coexistence implies that interlayer order does not diminish the physical significance of the $V_2Se_2O$ family. By contrast, it introduces further richness to explore and suggests that interlayer magnetic order in this family requires case-by-case assessment. Overall, the layered structure and robust intralayer CSML in $V_2Se_2O$-family altermagnets establish them as promising platforms for exploring unconventional spin responses in low-dimensional systems and spintronic applications.

### *Quasi-1D electronic structures*

Besides the layered properties of the $V_2Se_2O$ family, another key feature is its quasi-one-dimensional (quasi-1D) electronic structure. Across a series of $V_2Se_2O$-family altermagnets, two bands with opposite spin polarizations near the Fermi level exhibit orthogonal quasi-1D dispersions, forming intersecting, grid-like Fermi surfaces (Fig. 1c). With the in-plane $x$ and $y$ axes defined along the $V_A$–O–$V_A$ and $V_B$–O–$V_B$ chains, respectively, the band dominated by the $d_{xz}$ orbital of $V_A$ disperses strongly along $k_x$ while remaining relatively flat along $k_y$. Correspondingly, due to the $C_4$ symmetry connecting different sublattices, the $d_{yz}$ of $V_B$ with opposite spin disperses strongly along $k_y$ while remaining flat along $k_x$. This electronic structure anisotropy originates from the local distorted $VO_2X_4$ (X = Se, Te) octahedra on the two sublattices, which are rotated by 90° relative to each other (Fig. 1a, b): on sublattice A (B), the $d_{xz}$ ($d_{yz}$) orbital is aligned with the V–O–V bond along $x$ ($y$), favoring much stronger hopping along the V–O–V pathway than along the V–X–V pathway. Consequently, this pronounced hopping anisotropy drives strong dispersion along the respective V–O–V direction while suppressing dispersion along the orthogonal V–X–V direction, giving rise to the quasi-1D character in this family. Critically, this quasi-1D dispersion persists even in the nonmagnetic state, indicating its structural and orbital origin.

More importantly, the interplay of these orthogonal quasi-1D bands with magnetism, spin–orbit coupling (SOC), and collective orders gives rise to rich emergent phenomena. For example, these bands possess opposite eigenvalues under the horizontal mirror symmetry $M_z$, which protects their crossings and stabilizes nodal points/lines in the mirror-invariant planes even in the presence of intrinsic SOC [12]. In contrast, breaking $M_z$, for example, via a perpendicular electric field or surface asymmetry, induces Rashba SOC, which hybridizes the crossing bands and opens finite gaps. Meanwhile, under altermagnetic order, the two branches carry opposite spin polarizations and therefore intersect independently. Conversely, in the nonmagnetic state, both branches are spin-degenerate, allowing spin-conserving orbital hybridization. Furthermore, nesting-driven charge or spin order can similarly reconstruct and gap these quasi-1D branches. Taken together, these quasi-1D bands not only support highly anisotropic transport and Fermi-surface nesting, but also intertwine with other degrees of freedom, offering a versatile platform for emergent low-dimensional physics.

### ***Versatile electronic orders***

Additionally, diverse emerging orders, including charge/spin density waves and surface reconstructions, can interact with CSML and lead to rich novel physics. In K-intercalated $V_2Se_2O$, for example, Wang et al. identify a $\sqrt{2} \times \sqrt{2}$ spin-density-wave (SDW) modulation superimposed on the underlying altermagnetic order, with a resulting hard gap (~20 meV) revealed by spectroscopy [6]. This SDW modulation is revealed by four distinct types of arrow-shaped V-site defects, whose alternating arrangement along the diagonal reveals a doubled unit cell, and can be distinct from the surface reconstruction. In Rb-intercalated $V_2Se_2O$, Mu et al. further identify a long-period spin modulation (~12 nm) alongside the short-period $\sqrt{2} \times \sqrt{2}$ modulation, interpreted as two length scales of incommensurate SDW states [8] (see also D. Mu et al., revised manuscript, 2026). This long-period modulation determines the preferred spin-majority channel in defect-induced QPI patterns, whose sign alternates between neighboring regions of opposite spin contrast, connecting the collective magnetic-order modulation to spin-selective scattering. Meanwhile, a surface Rb reconstruction has also been observed in Rb-intercalated $V_2Te_2O$. More recently, Yin et al. reveal a hierarchy of electronic orders in the same material [10]. They identify a primary $\sqrt{2} \times \sqrt{2}$ reconstruction $q_1$, an axis-aligned nematic modulation $q_2$, and an additional off-axis component ($q_3 = q_1 \pm q_2$) as the direct result of preceding components. Moreover, their evolution across regions of different local doping and with temperature supports a hierarchy of coupled density-wave instabilities.

In conclusion, the interplay of CSML with the layer degree of freedom, quasi-1D electronic bands, and diverse density-wave orders opens a rich landscape for additional emergent phases and unconventional responses. Symmetry-based tight-binding models provide a unified starting point for incorporating this coupled mechanism alongside novel responses [13]. For example, an η-like staggered superconducting state has been proposed, together with phase-sensitive Josephson measurements for detection [14]. Meanwhile, transport signatures associated with CSML can also be explored, where a B-type quadratic planar Hall response has been proposed to be a complementary transport signature for magnetic structures [15]. Collectively, these theoretical and experimental advances broaden the role of CSML in the $V_2Se_2O$ family from characterizing spin textures to exploring intertwined orders and emergent physics.

## **Summary and outlook**

Spin-polarized STM studies of the $V_2Se_2O$ family now connect the theoretical prediction of CSML [1,2] to atomic-scale, dual-space experimental verification [6–9]. By correlating $C$-paired sublattice environments in real space with CSML-governed scattering in momentum space, these studies establish a self-consistent benchmark for identifying altermagnetism, as well as its coupling with layer degrees of freedom, quasi-1D bands and collective density-wave orders [3–10]. Beyond defining and identifying altermagnetism, crystal symmetry $C$ provides a guiding framework to engineer unconventional responses and control altermagnetic order. For instance, it identifies the switching-symmetry-breaking mechanism that enables deterministic magnetic switching in altermagnetism [16], guiding read and write procedures in altermagnetic spintronics. Finally, symmetry-guided chemical design extends these directions from intercalated crystals to predicted monolayer candidates based on the $V_2Se_2O$ family [11], where dual-space spin-polarized STM offers a natural route to verify and manipulate altermagnetism in the true two-dimensional limit.

# Declarations

## Availability of data and material

No new datasets were generated or analyzed for this Perspective. The results discussed are drawn from the cited literature.

## Competing interests

The authors declare that they have no competing financial or non-financial interests.

## Funding

This work is supported by the Hong Kong Research Grants Council (CRS_HKUST603/25, C6046-24G, 16304523, 16311125, 16311226, and AoE/P-604/25R).

## Authors' contributions

Xingkai Cheng and Junwei Liu jointly conceived this Perspective, reviewed the literature, and wrote and revised the manuscript.

## Acknowledgements

Not applicable.